\documentclass{aa}  
\usepackage{graphicx}
\usepackage{txfonts}

\usepackage{xcolor}

\bibpunct{(}{)}{;}{a}{}{,}

\begin{document}

   \title{The evolving inner discs of two FUor objects with optical interferometry}

   \author{A. Labdon
            \inst{1}
            \and
            F. Lykou
            \inst{2}
            \and
            \'{A}. K\'{o}sp\'{a}l
            \inst{2}
            \and  
            D. Daza
            \inst{1,3}
            \and  
            S. Kraus
            \inst{4}
            \and  
            P. \'{A}braham
            \inst{2}
            \and
            J. Varga
            \inst{2}
            \and
            Th. Henning
            \inst{5}
            \and
            W. Brandner
            \inst{5}
            \and
            F. Cruz-S\'{a}enz de Miera
            \inst{6}
            \and
            A. Kreplin
            \inst{4}
            \and
            M. Cure
            \inst{7}
          }

   \institute{
   (1) European Southern Observatory, Casilla 19001, Santiago 19, Chile \\
   (2) Konkoly Observatory, HUN-REN Research Centre for Astronomy and Earth Sciences, Konkoly Thege Mikl\'{o}s \'{u}t 15-17. 1121 Budapest, Hungary \\
   (3) Niels Bohr Institute, Astrophysics and Planetary Science \\
   (4) University of Exeter, School of Physics and Astronomy, Astrophysics Group, Stocker Road, Exeter, EX4 4QL, UK\\
   (5) Max Planck Institute for Astronomy, K\"onigstuhl 17, 69117 Heidelberg, Germany \\
   (6) Univ Toulouse, CNES, CNRS, IRAP, Toulouse, France \\
   (7) Instituto de Física y Astronomía, Universidad de Valparaíso. Av. Gran Bretaña 1111, Casilla 5030, Valparaíso, Chile \\
   }

  \abstract
   {
   FU Orionis objects are the most extreme examples of episodic accretion in young stars. The inner discs of such objects tell a complex story about the causes of outbursts and the feedback of outbursts on disc structure and temperature.
   }
   {
   We aim to investigate the evolution of the inner discs of two FUor stars using a combination of archival and newly obtained Very Large Telescope Interferometer (VLTI) data.
   }
   {
   We use a combination of AMBER and GRAVITY data from the VLTI, obtained with the Unit Telescopes (UTs). We perform SED analysis in conjunction with geometric visibility modelling to determine the basic disc structure and search for variability in the disc's structure and flux. We employ these methods on the well-known FUor objects V646 Pup and V883 Ori.
   }
   {
   For the case of V646 Pup, we find that the inner disc has faded dramatically between the 2014 and 2024 epochs, a fading also seen in the WISE light curves. We interpret this as the depletion of the inner disc as the outburst 'switches off'. From the disc geometry, we also find a strong misalignment between the inner and outer discs, as seen in the ALMA observations. In the case of V883 Ori, we find a very compact, hot inner disc, deeply embedded within the over-resolved background flux of an envelope. We see no evidence of inner disc variability on decadal timescales in V883 Ori. However, a potential misalignment is also seen between the inner and outer discs. 
   }
   {
   We find two very different inner discs for the two objects investigated, highlighting the wide variety seen across the FUor sub-class. We also, for the first time, observe the potential 'switching-off' of the outburst of V646 Pup.
   }

   \maketitle
%

\section{Introduction} \label{sec:intro}

    It is now well understood that accretion in young stellar objects (YSOs) is not a steady-state process, but is variable and frequently episodic \citep{Audard14}. Including variable/episodic accretion into star formation models can help answer several long-standing questions, such as how stars achieve their final mass \citep{Fischer23}. In addition, episodic accretion may also be a solution to the young star luminosity problem, where YSOs are known to be 10-100 times less luminous than expected from steady-state accretion models \citep{Kenyon95,Evans09}.

    The most well-known class of episodic accretors are FU Orionis-type objects, or FUors. These stars are characterised by extreme, rapid brightening events of $4-6\,\mathrm{mag}$ on timescales from weeks to years. This is followed by protracted dimming on timescales of decades to centuries \citep{Hartmann96,Herbig07, Kra16,Szabo21,Szabo22}. During such outbursts, the accretion rates can increase to $\sim 10^{-4}\,\mathrm{M_\odot yr^{-1}}$ as the system transitions from magnetospheric to boundary-layer accretion scenarios. It is thought that most YSOs will exhibit episodic accretion during their early evolution and will undergo multiple outburst events over their lifetime. However, fewer than 100 FUor-type stars are known \citep{Contreras25}, with only a small subset seen 'switching-on' and only a handful 'switching-off' \citep[e.g.][]{Kospal20}. 

    V646\,Pup (also known as Bran 76 or BBW 76) is often described as a twin of FU Orionis due to their spectral similarities \citep{Eisloeffel90,Reipurth02}, although the initial outburst was never observed in V646 Pup. It has a similar stellar mass at $\sim0.6\,M_\odot$ to FU Ori but a lower accretion rate ($10^{-7}~\mathrm{M_\odot yr^{-1}}$) \citep{Zhu08,Gramajo14}. The full stellar properties are described in Table\,\ref{table:Stellar}. \citet{Kospal21} use ALMA to reveal a moderately inclined compact disc with a mass of $0.16\,M_\odot$. There are indications that V646\,Pup has been slowly fading since at least 1983 \citep{Reipurth02,Siwak20}, although consistent photometry is missing for much of its history. 
    
    V883\,Ori is a $1.3\,\mathrm{M_\odot}$ star located in the Orion star-forming region, we assume the distance of cluster for this object at $388\,\mathrm{pc}$ \citep{Kounkel18}. The full stellar properties are described in Table\,\ref{table:Stellar}. V883\,Ori was first proposed as an FUor star by \citet{Strom93} when it was noticed that the luminosity was steadily decreasing based on previous observations; such slow fading is symptomatic of FUor-types. The FUor nature of the source was further confirmed by \citet{Connelley18} through a near-infrared slit spectrum that presented the seven spectral features that characterize FUors. ALMA observations by \citet{Cieza16} found a water snow-line located at $\sim42\,\mathrm{au}$, very distant from the central star compared to quiescent young stellar objects (YSOs). Such a distant snow line is consistent with enhanced viscous heating in the inner disc, which sublimates icy grains and pushes the snow line to larger radii. \citet{Cieza16} also suggested that a distant snow-line inhibits star formation processes in the hot inner disc by inhibiting particle coagulation. 
    
    Later ALMA observations by \cite{Ruiz17} provide evidence of a slow, wide outflow from the object. While outflows are expected amongst FUors, the slow speed and wide opening angle of the flow make V883 unique in the class. APEX observations by \citet{White19} were able to constrain the outflow rate ($2\times10^{-6}\,\mathrm{M_\odot yr^{-1}}$) and the mass infall rate from the envelope ($2\times10^{-6}\,\mathrm{M_\odot yr^{-1}}$). Such values are lower than the accretion rate, as expected for an outbursting object. \citet{White19} also conclude that the structures of the outflows and the envelope are consistent with a multiple outburst scenario, supporting the hypothesis that FUor outbursts are not one-off events, but are episodic \citep{Hartmann96,Audard14}. The mass of the envelope is estimated to be $0.138\,\mathrm{M_\odot}$ \citep{Cruz23}.

        \begin{table}[]
        \caption{\label{table:Stellar}Stellar parameters of the V883\,Ori  and V646\,Pup systems.} \label{StellarParams}
        \centering
        \begin{tabular}{c c c} 
            \hline
            \noalign{\smallskip}
            Parameter  &  Value &   Reference   \\ [0.5ex]
            \hline
            \noalign{\smallskip}
            V646 Pup & & \\
            \hline
            \noalign{\smallskip}
            Distance & $1040\pm11~\mathrm{pc}$ & (1)  \\
            $A_V$ & $1.6\pm0.2\,\mathrm{mag}$ & (6) \\
            $M_*$ & $\sim0.6~\mathrm{M_\odot}$ & (7,8) \\
            $T$ & $\sim5-6000\,\mathrm{K}$ & (5,7) \\
            $\dot{M}$ & $\sim10^{-7}~\mathrm{M_\odot yr^{-1}}$ & (5) \\
            [1ex]
            \hline
            \noalign{\smallskip}
            V883 Ori & & \\
            \hline
            \noalign{\smallskip}
            Distance & $\sim388~\mathrm{pc}$ & (9)  \\
            $A_V$ & $20.8\pm0.7\,\mathrm{mag}$ & (2) \\
            $M_*$ & $\sim1.3~\mathrm{M_\odot}$ & (4) \\
            $T$ & $\sim6-7000\,\mathrm{K}$ & (2,5) \\
            $\dot{M}$ & $\sim10^{-4/-5}~\mathrm{M_\odot yr^{-1}}$ & (2,4) \\
            \hline
        \end{tabular}
        \tablebib{
        (1) \citet{BailerJones18};(2)~\citet{Carvalho25} ;(3)~\citet{Caratti12}; (4)~\citet{Cieza16};(5)~\citet{Gramajo14};(6)~\citet{Connelley18}; (7)~\citet{Reipurth02};(8)~\citet{Zhu08};~\citet{Kounkel18}
        }
    \end{table}

    Most recently, \citet{Carvalho25} used high-resolution spectroscopy to model the innermost regions of V883 Ori. They used a thin viscous accretion model and found a hot, moderately inclined ($\sim 38^\circ$) inner disc with an inner radius of $5.86\,R_\odot$. This hot, compact disc is similar to other observations of FUor inner discs, notably FU Ori \citep{Labdon21}.

        \begin{table*}[h!]
        \caption{\label{table:LOG}Observing log for all VLTI obsservations.}
        
        \centering
        \begin{tabular}{c c c c c c} 
            \hline
            \noalign{\smallskip}
            Date  &  Beam  & Waveband & Spectral  &  Stations  & Calibrator \\ [0.5ex]
              & Combiner &  &  Resolution &    &  (UDD [mas]) \\ [0.5ex]
            \hline
            \noalign{\smallskip}
            V646 Pup & & & & \\
            \hline
            \noalign{\smallskip}
            2015-01-06 &  AMBER & K & LOW/$R=\mathrm{50}$ & UT1-UT3-UT4  & \object{HD\,69669} ($0.137\pm0.003$) \\
            2024-03-28 &  GRAVITY & K & HIGH/$R=\mathrm{4000}$ & UT1-UT2-UT3-UT4  & \object{CD-33 4224} ($0.216\pm0.001$) \\
            \hline
            \noalign{\smallskip}
            V883 Ori & & & & \\
            \hline
            \noalign{\smallskip}
            2009-12-06 &  AMBER & K & LOW/$R=\mathrm{50}$ & UT1-UT3-UT4  & \object{HD\,33802} ($0.31\pm0.03$) \\
            2009-12-31 &  AMBER & K & LOW/$R=\mathrm{50}$ & UT1-UT2-UT4  & \object{HD\,37128} ($0.32\pm0.02$) \\
            2010-12-17 &  AMBER & K & LOW/$R=\mathrm{50}$ & UT2-UT3-UT4  & \object{HD\,41547} ($0.39\pm0.01$) \\
            2011-12-09 &  AMBER & K & LOW/$R=\mathrm{50}$ & UT3-UT1-UT4  & \object{HD\,41794} ($0.20\pm0.01$) \\
            2011-12-10 &  AMBER & K & LOW/$R=\mathrm{50}$ & UT3-UT2-UT4  & \object{HD\,34203} ($0.26\pm0.01$) \\
            2011-12-10 &  AMBER & K & LOW/$R=\mathrm{50}$ & UT3-UT2-UT4  & \object{HD\,57415} ($0.27\pm0.01$) \\
            2023-12-07 &  GRAVITY & K & MEDIUM/$R=\mathrm{500}$ & UT1-UT2-UT3-UT4  & \object{HD\,40937} ($0.245\pm0.006$) \\
            [1ex] 
            \hline 
        \end{tabular}
        \tablefoot{
        All uniform disc diameters (UDD) quoted were obtained from the JMMC stellar diameters catalog (JSDC) \citet{Bourges14}.
        }
    \end{table*}

    The survey of FUor-type objects by \citet{Cruz23} estimated an envelope mass of $0.016\,\mathrm{M_\odot}$, significantly lower than the more embedded V883 Ori. They also find no evidence of outflows. V646\,Pup remains relatively understudied compared to other FUor-type stars, including V883 Ori.

    Work by \citet{Quanz07} identified two main groups of FUor-type objects based in the presence of an envelope. They place V646\,Pup as a category 2 FUor based on the silicate emission feature and an SED that can be modelled well by a simple flared accretion disc model. V883\,Ori is categorised 1 FUor, based on its substantial envelope, leading to silicate and ice absorption features. 
    
    The inner discs of FUor objects hold the keys to understanding these extreme objects. It is the ideal place to search for the triggers of FUor outbursts, such as close companions and fragmented or warped discs. These regions also allow us to explore the outburst's effects on the disc, drawing conclusions about planet-formation processes in the most extreme environments. For both V646\,Pup and V883\,Ori, the inner discs have never been spatially resolved. 
    
        \begin{figure}[b!]
        \centering
        \includegraphics[width=\columnwidth]{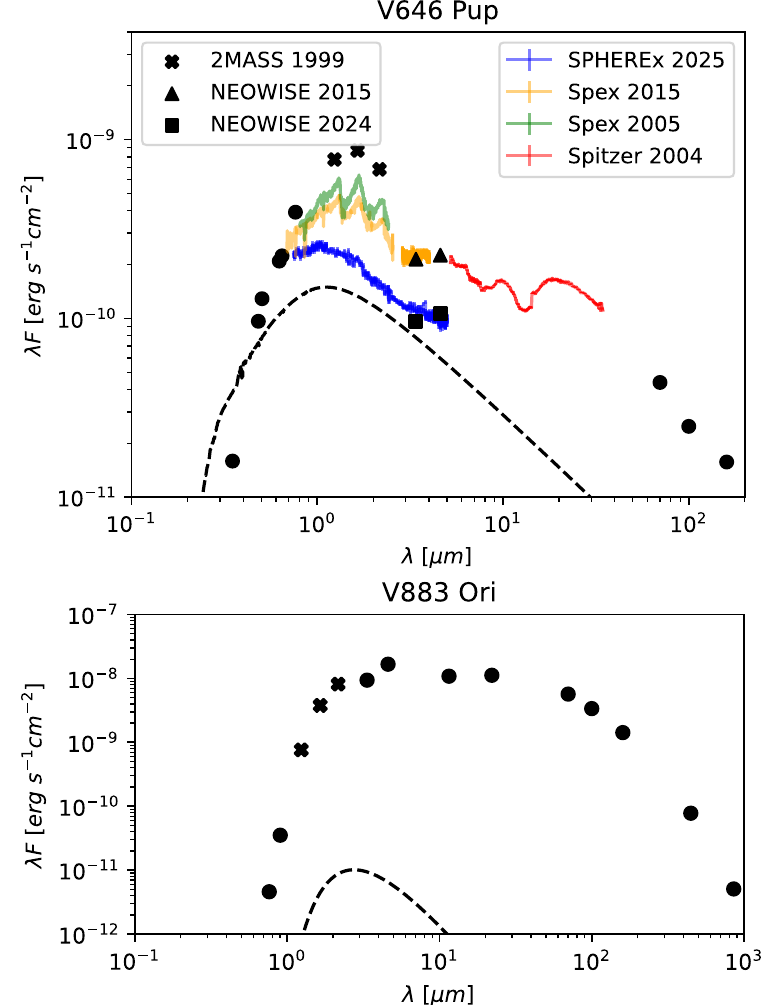}
        \caption{Spectral Energy Distributions of the two objects studied in this sample. The black points are the photometry, from the sources described in Appendix\,\ref{sec:AppPhot}. In black dashes are the approximated stellar component to the SED, based on the stellar parameters presented in Table\,\ref{StellarParams}. Upper panel shows the SED of V646 Pup, including supplementary spectroscopy from Spitzer (red), IRTF/SpeX (yellow and green) and SPHEREx (blue).}
        \label{fig:AllSEDs}
    \end{figure}
    
    In this paper, we present the first spatially resolved observations of the inner discs of V646\,Pup and V883\,Ori. We analyse a mixture of archival AMBER and newly obtained GRAVITY data to explore the inner discs of these objects and their variability across multiple observing epochs. In Section \ref{Observations} we detail the observations and data reduction used in this work. In Section \ref{SEDs}, we build and describe the spectral energy distributions of these objects to put the interferometric results in context. In Section \ref{GeoMod}, we analyse the interferometric data using geometric modelling to build a picture of the inner-disc environment. In Section \ref{Companions}, we present our efforts to detect stellar or sub-stellar companions. In Section \ref{Discuss}, we discuss our results, and in Section \ref{Conclusion}, we draw conclusions.

    \section{Observations} \label{Observations}
    
    This work combines unpublished archival AMBER data with new GRAVITY data. Both AMBER and GRAVITY observations combined the 8.2\,m Unit Telescopes (UTs) of the Very Large Telescope Interferometer (VLTI) with baselines \textit{B} between 40 and 130\,m, reaching an angular resolution of $\mathrm{\lambda/2Bmax = 1.7\,mas}$ at a wavelength of $\mathrm{\lambda = 2.2\,\mu m}$. A log of the observations is presented in Table\,\ref{table:LOG}.

    AMBER was a first-generation instrument at the VLTI, capable of combining up to 3 telescopes in the H and K bands \citep{Petrov07,Tatulli07}. All data have been reduced using the AMBER data reduction library (AMDLIB\footnote[1]{https://www.jmmc.fr/english/tools/data-processing/other-instruments-81/amber\#download}) version 3.0.9. The data were reduced using a frame-selection criterion: only frames with piston better than $10\,\mu m$ were selected, and only the 20\% of files with the best signal-to-noise were retained. In this way, we ensure that only the highest-quality data is used. The data quality in the H-band for all observations was too poor; therefore, we present only K-band AMBER data.

    For the 2015 AMBER epoch of V646 Pup, data concerning baseline UT1-UT4 were not recoverable due to poor fringe tracking performance. From inspection, it appears only either UT1-UT3 or UT3-UT4 baselines were tracking at one time.

    GRAVITY is a second-generation VLTI instrument, capable of combining four telescopes in the K band \citep{GRAVITY17}. We processed all the data using the standard GRAVITY data-reduction pipeline with standard parameters \citep{Lapeyrere14}. The data for V883\,Ori were obtained at medium spectral resolution ($R=500$), while those for V646\,Pup were obtained at high spectral resolution ($R=4000$). However, due to the low signal-to-noise and lack of spectral features in the V646\,Pup data, we bin the data to match the medium resolution.

    The uv coverage from all AMBER and GRAVITY observations is shown in Appendix\,\ref{AppUV}.

\section{Photometry} \label{SEDs}

\subsection{Spectral energy distributions}

The Spectral Energy Distributions (SEDs) are compiled from various photometric sources as listed in Appendix\,\ref{sec:AppPhot}. As such, the photometry does not represent the variability of the sources. For the case of V883\,Ori, \citet{Carvalho25} show only minimal variability in the long-term light curve. On the other hand, V646\,Pup has changed significantly as discussed in later sections. In Figure\,\ref{fig:AllSEDs} we show the compiled SEDs for the two objects.

For both objects, we show an approximation of the stellar atmosphere based on the values of stellar parameters shown in Table\,\ref{table:Stellar}. The true stellar parameters are difficult to estimate, as FUor spectra are typically dominated by disc and accretion emission at all wavelengths, while frequently being deeply embedded in their formation environment. The model atmospheres are taken from \citet{Kurucz04} and reddened based on the extinction. These models are not designed to accurately represent the stars, but to provide an estimate of the excess at all wavelengths. 

The SED of V646\,Pup is also mostly dominated by the hot inner disc, but there is a larger stellar contribution to the flux than in the case of V883\,Ori. In the UV, the star dominates the emission, indicating a limited accretion shock excess. The disc begins to dominate across the visible and NIR range. We also show supplementary multi-epoch spectroscopy from IRTF/SpeX \citep{Rayner98} and SPHEREx \citep{Bock26} in the infrared. This highlights the dramatic changes in the shape and excess of the SED. We estimate the fading rate across the NIR to be $0.039$, $0.046$ and $0.048\,\mathrm{mag\,yr^{-1}}$ in the J, H and K bands respectively. The fading and variability is discussed further in Section\,\ref{sec:LCs}. 

\begin{figure*}[ht!]
    \centering
    \includegraphics[width=\textwidth]{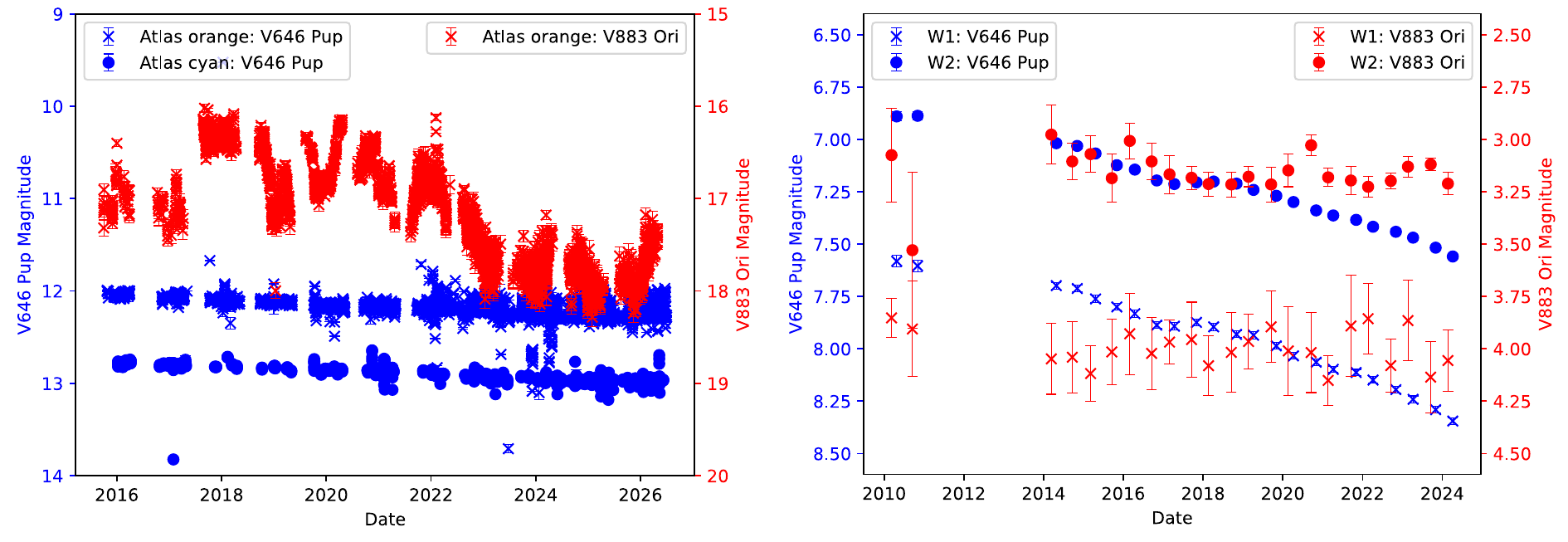}
    \caption{LEFT: ATLAS optical light curves. The blue data points correspond to V646 Pup on the left-hand ordinate, while the red points correspond to V883 Ori on the right-hand ordinate. The crosses represent the 'orange' filter at $560-820\,\mathrm{nm}$, and the filled circles represent the 'cyan' filter at  $420-650\,\mathrm{nm}$. RIGHT: WISE light curves for V646 Pup and V883 Ori. The colour scheme matches that of the left plot. The crosses represent the WISE 1 band at $\sim3.3\,\mathrm{\mu m}$, and the filled circles represent the WISE 2 band at $\sim4.6\,\mathrm{\mu m}$.}
    \label{fig:Both_WISE}
\end{figure*}

The SED of V883\,Ori is dominated by hot disc emission. Given the known stellar parameters, the star forms a minority component, even in visible/ultraviolet wavelengths. In the K-band (AMBER/GRAVITY wavelengths), based on the stellar parameters from the literature, the star only contributes $0.07\%$ of the total flux. Such a scenario is common in FUor-type stars, where the inner disc is so hot that it dominates the SED, in combination with accretion shocks \citep{Labdon21}. V883\, Ori is also known to have a very high line-of-sight extinction $A_V = 20.8$ \citep{Carvalho25}, as the central object and disc are seen through a dense envelope.

The differences between the SEDs of the two objects highlights that the objects are at different stages in the evolution of their outbursts, with V883\,Ori at the peak of its outburst, dominated by accretion shock and disc emission. While V646\,Pup is at a later stage of the outburst and is potentially returning to quiescence.

\subsection{Light curves} \label{sec:LCs}

Given the long time baseline of the interferometric observations, it was important to assess long-term variability in the objects. The most reliable source of long-term photometry at infrared wavelengths is from WISE. The NEOWISE mission provided mid-infrared photometry with a cadence of $\sim6\,\mathrm{months}$. The light curves are filtered for bad photometric measurements and corrected for saturation bias. The light curves of both objects are presented in Figure\,\ref{fig:Both_WISE}. It shows that for V646 Pup. the brightness has been decreasing steadily since at least 2010. In the WISE 1 band at $\sim3.3\,\mathrm{\mu m}$, the object has decreased in brightness by $\sim0.6\,\mathrm{mag}$ while in WISE 2 at $\sim4.6\,\mathrm{\mu m}$, the decrease is similar at $\sim0.7\,\mathrm{mag}$. Given the infrared fading of the object, we can expect dramatic differences in the interferometric data from 2015 and 2024. 

The infrared light curves of V883\,Ori, also shown in Figure\,\ref{fig:Both_WISE}, show only very small-scale variability in both WISE bands with no clear long-term trends. Although the error bars in the WISE 1 band are large, we cannot rule out variability below $\sim0.2\,\mathrm{mag}$. Our interferometric observations are in the K band at $2.2\,\mu m$, where we lack reliable photometric monitoring. The K band variability is likely closer to, but slightly stronger than, the WISE 1 variability than the optical. As such, do not expect large differences between the multiple epochs of interferometric data. 

We also compile the optical light curves from the ATLAS experiment; these are shown in Figure\,\ref{fig:Both_WISE}. In the optical, V646\,Pup has steadily decreased in brightness; between 2016 and 2025 the object has decreased by $\sim0.3\,\mathrm{mag}$ in both the 'orange' ($560-820\,\mathrm{nm}$) and 'cyan' ($420-650\,\mathrm{nm}$) ATLAS wavebands. This trend can also be seen in long-term light curves going back to at least 1984 \citep{Reipurth02,Siwak20}.

In contrast, V883\,Ori shows significant optical variability, highly stochastic in nature. The 'orange' filter light curve varies dramatically between $\sim16.5\,\mathrm{mag}$ and $\sim18.2\,\mathrm{mag}$ over the past decade of observations. 

Due to the limited spatial resolution of the photometric sources, we cannot separate stellar variability from disc variability. The origin of the variability seen in the optical and infrared is very likely the same.

\subsection{GRAVITY acquisition camera}

The GRAVITY acquisition camera provides an H-band adaptive optics-assisted image for each of the four (8m) telescopes at the VLTI. This camera is designed as an auxiliary system for field guiding rather than for scientific output. Nonetheless, some rudimentary science can be extracted. The camera runs with an integration time of 0.7s, but the exposures are stacked and processed (bad-pixel and dark subtraction) as part of the data-reduction pipeline.

The field-of-view of the acquisition camera is approximately 2 arcseconds in diameter, with a pixel resolution of $17\,\mathrm{mas}$. For both V883 Ori and V646 Pup, we detect no significant off-centre point source in the images. There is no companion within a 2 arcsecond radius of the primary target, although the upper limit on detection is poor due to the lack of a coronagraph. 

In addition, we perform a photometric measurement of V646\,Pup to determine its brightness at the time of observation. We use the calibrator star CD-33\,4224 as the flux standard, although it was not chosen for this purpose and the image is from a separate telescope pointing, which increases the inherent error in the measurement. We find a H-band magnitude of $9.4\pm0.3$, compared to the 2MASS H-band magnitude of $8.35$. This is a decrease of $\sim1$ magnitude, similar to that observed in WISE.

\section{Geometric modelling} \label{GeoMod}

Optical interferometric data are best understood by applying simple geometric models to visibilities and closure phases. These geometric models are often simple, typically consisting of point sources representing unresolved stars, combined with Gaussian and ring models representing the disc. We employ the tool \textit{PMOIRED} (Parametric Modelling of Optical Interferometric Data) \citep{Merand22} for the modelling. Our modelling makes use of bootstrap derived parameters without Baysian posteriors in order to demonstrate the stability of fitting process and accurately estimate errors on fitted parameters. All results presented here are the result of this bootstrapping methodology, the resultant corner plots are shown in Appendix\,\ref{AppA}.

\subsection{V646 Pup}

\subsubsection{AMBER}

The AMBER data of V646\,Pup are best fit by a simple Gaussian profile combined with a central point source representing the star. In order to fit the slope of the visibilities, we also model the spectral dependence using a simple model: 
\begin{equation} \label{eq:index}
    f_A(\lambda / \lambda_c)^{f_B}
\end{equation}
Where $f_A$ and $f_B$ represent the amplitude and exponent of the flux, and $\lambda_c = 2.27$, the central wavelength of the observations. We find a Gaussian disc with an $FWHM = 6.12\pm0.49\,\mathrm{mas}$, and spectral parameters of $f_A = 0.65\pm0.04$, and $f_B = -2.06\pm0.29$. The poor baseline coverage of the AMBER data does not allow us to constrain the inclination or position angle of the disc, but the data is well-fitted by assuming a simple face-on model. In this 2015 dataset, the disc-to-total flux ratio is $\sim40\%$, with the central star contributing the remaining flux to the inner regions of the system. The squared visibilities and best-fit model are shown in Figure\,\ref{fig:V646_vis}.

The one closure phase triangle present in this dataset shows no deviation from $0^\circ$, hence no deviation from circular symmetry.

\subsubsection{GRAVITY}

The GRAVITY data, taken 9 years after the AMBER data, show a remarkably different structure to the visibilities, despite very similar wavelength and uv coverage. The disc is at the limit of detectability. For this dataset, we find that the same point source with a Gaussian provides a very good fit to the data, allowing direct comparison with the AMBER data. 

\begin{figure}
    \centering
    \includegraphics[width=\columnwidth]{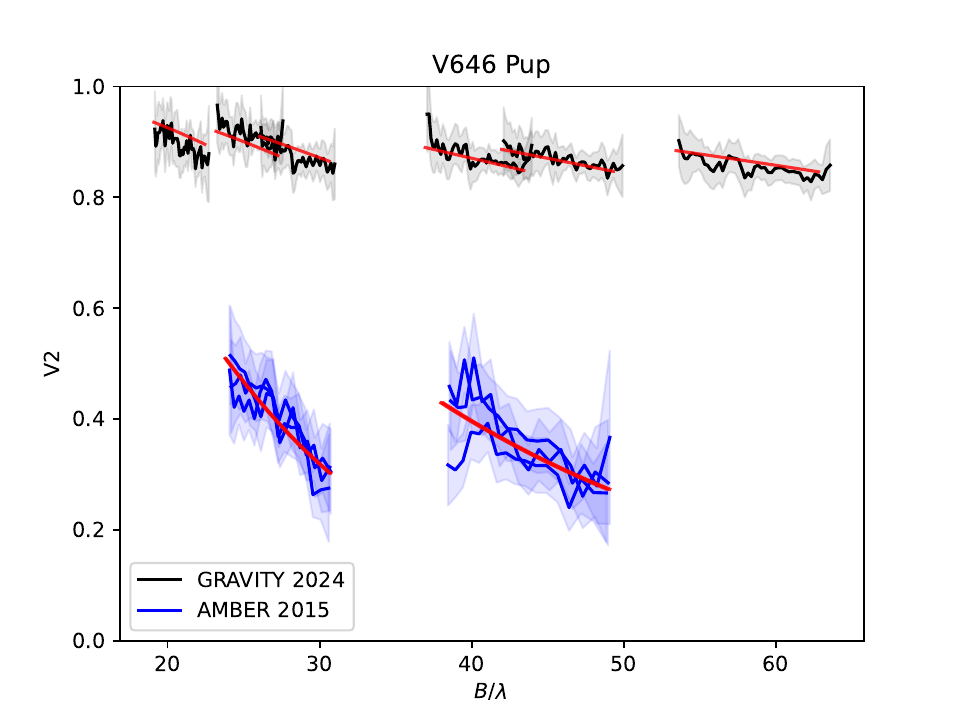}
    \caption{V646 Pup AMBER and GRAVITY squared visibilities and model fits. The blue lines and shaded regions are the AMBER data and associated errors. The black lines and shaded regions are the GRAVITY data and associated errors. The best-fit models for both datasets are shown in red, as described in the relevant sections.}
    \label{fig:V646_vis}
\end{figure}

We find $FWHM = 5.61\pm0.82\,\mathrm{mas}$, within the error bars of the 2015 epoch. The larger error bars in the GRAVITY data arise from the disc's very low flux contribution. The spectral parameters change to $f_A=0.079\pm0.005$, and $f_B = -1.53\pm0.30$. Hence, the disc-to-total flux ratio is only $\sim7\%$, a drastic reduction in flux since 2015. The change to the spectral slope is only moderate. Even with the improved uv coverage offered by GRAVITY, we find no evidence of an inclined disc  likely due to the low disc flux contribution, and continue to use a fully face-on model. The squared visibilities and best fit model are shown in Figure\,\ref{fig:V646_vis}. The closure phases here also show no deviation from circular symmetry. 

\begin{table}[b]
    \centering
    \begin{tabular}{c c c}
     \textbf{Parameter} & \textbf{2015} & \textbf{2024} \\
     \hline
     \noalign{\smallskip}
     $FWHM$ & $6.12\pm0.49\,\mathrm{mas}$ & $5.61\pm0.82\,\mathrm{mas}$ \\
     $INC$ & $0.0^\circ$ & $0.0^\circ$ \\
     $f_A$ & $0.65\pm0.04$ & $0.08\pm0.001$ \\
     $f_B$ & $-2.06\pm0.29$  & $-1.53\pm0.30$ \\
    \hline
    \end{tabular}
    \caption{Parameters of the best fit parametric model for the data of V646\,Pup. The parameters $f_A$ and $f_B$ are constants in Equation\,\ref{eq:index} that model the spectral indices of the individual components. }
    \label{tab:V883_Grav_results}
\end{table}

\subsection{V883 Ori}

As described in Section\,\ref{SEDs}, the spectrum of V883\,Ori is dominated by disc emission and the star contributes less than $0.1\%$ across the NIR. As such, we do not include a central point source in the geometric models, as it does not contribute to the interferometric observables. For the V883\,Ori models, we require a background or 'halo' component that represents completely resolved flux within the interferometric field of view. Such a component is often required when modelling embedded objects \citep{Ganci24,Setterholm25}. 

\subsubsection{AMBER}

A single model can model the AMBER data from all epochs, within the scatter of the poorer-quality data. This shows no variability in the physical structure or flux ratios of the model components over the 3-year observation period. 

The best-fit model is a simple Gaussian brightness distribution with a strong background component that fully accounts for the flux. As expected from the SED, the data do not require a central point-source star. With a constant background flux of $f_{bg} =1.0$, we find a disc with a $FWHM = 2.88\pm0.22\,\mathrm{mas}$ at an inclination and major axis position angle of $INC = 49.6\pm2.3^\circ$ and $PA = 6.0\pm5.5^\circ$, respectively. The flux of the disc is modelled with a spectrum, as in Equation\,\ref{eq:index}, where the constants $f_A=1.55\pm0.12$ and $f_B=0.12\pm0.23$. 

\begin{figure}[]
        \centering
        \includegraphics[width=\columnwidth]{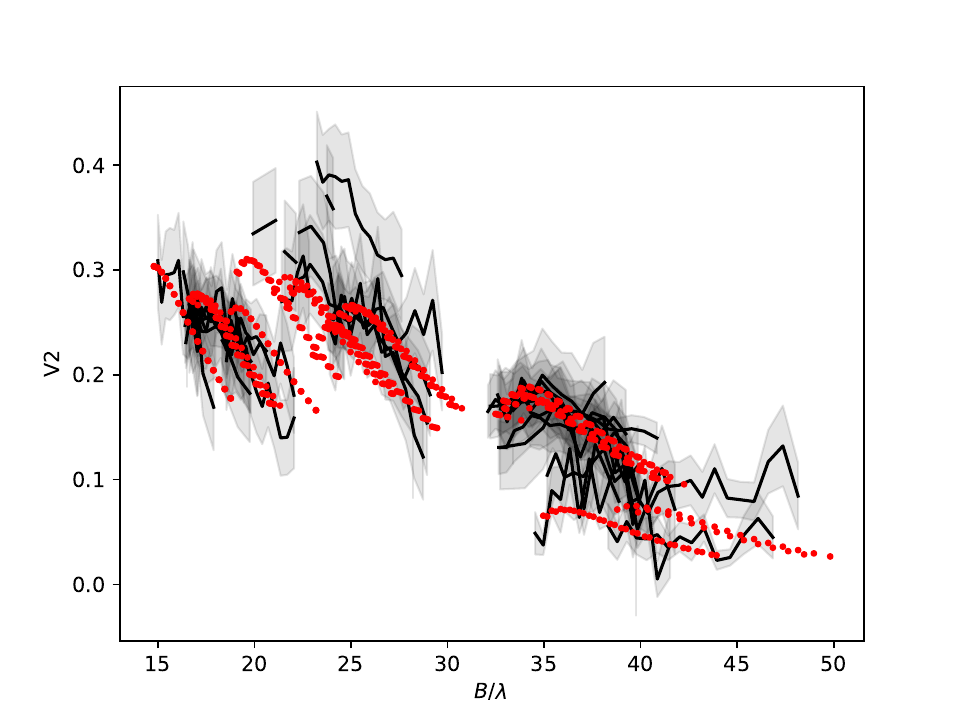}
        \caption{V883 Ori AMBER squared visibilities and the model adopted to describe the GRAVITY data. The black lines are the squared visibilities with shaded error bars. The red points show the results of the best-fit geometric model.}
        \label{fig:V883AMBER}
    \end{figure}

Although the best-fit model for the AMBER data is relatively simple, the data is also well fit by the more complex model required for the GRAVITY data described below. Figure\,\ref{fig:V883AMBER} shows the AMBER visibilities and the more complex GRAVITY best-fit model. The reduced $\chi^2$ value for the simple AMBER model is $3.4$, while for the more complex two-component GRAVITY model it is $3.1$, although the GRAVITY model contains increased degrees of freedom.

\subsubsection{GRAVITY}

\begin{figure}
    \centering
    \includegraphics[width=\columnwidth]{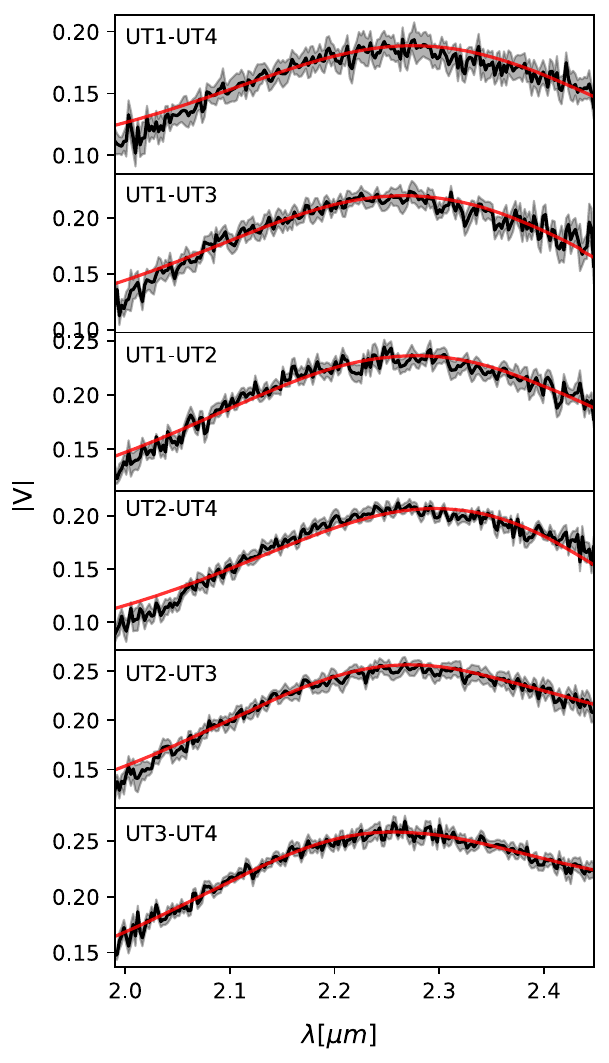}
    \caption{GRAVITY visibilities and best-fit model. The black line shows the data, and the grey-shaded regions indicate the errors. The red line shows the best-fit model visibilities. }
    \label{fig:GRAV_vis}
\end{figure}

The GRAVITY data for V883\,Ori are once again of superior quality to the older AMBER data. As shown in Figure\,\ref{fig:GRAV_vis}, each baseline has a distinctive spectral slope, with curves peaking in visibility close to the central wavelength and falling away towards the edges of the band. To account for these distinctive features a two-component disc model in which each component has a simple power-law spectrum. The two-component model allows us to assign a single spectral shape (and hence temperature) to each component. Several variations of the two-component model are explored with different Gaussian and ring-like geometries.

The final model parameters are shown in Tables\,\ref{tab:V883_Grav_results}. They consist of a central, small Gaussian disc of $FWHM = 1.63\pm0.32\,\mathrm{mas}$ with a moderate inclination of $INC\sim43.0^\circ$ and $PA\sim109^\circ$ measured east from north. This is combined with a larger outer disc modelled as a ring with a Gaussian radial profile. The radius of the centre of the ring was found to be $R_c=7.2\pm0.6\,\mathrm{mas}$ with a radial $R_{FWHM}=3.4\pm0.4\,\mathrm{mas}$. This outer ring has a similar inclination to the inner disc at $INC\sim47.0^\circ$, but a very different position angle of $PA\sim54^\circ$ measured east from north. A third component, a completely resolved background flux, is included to model this deeply embedded source. 

The spectral slope of the two disc components varies as shown in Table\,\ref{tab:V883_Grav_results}. The spectral slope is modelled using a simple power law shown in Equation\,\ref{eq:index}. The results show that the inner Gaussian disc is slightly bluer than the outer ring-like disc. This would be expected for a hotter inner disc and a cooler outer disc. The background flux has no spectral slope but contributes a flat flux across the K-band; this approximation holds for a single bandpass. 

\begin{figure*}
    \centering
    \includegraphics[width=\textwidth]{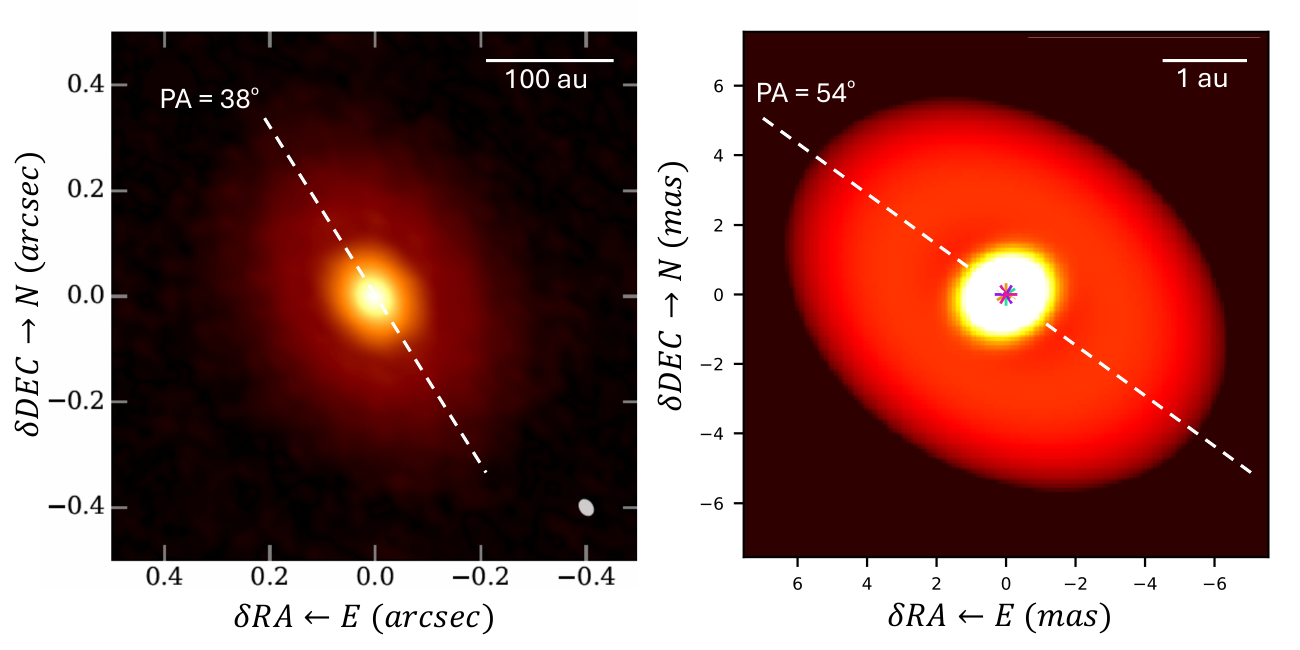}
    \caption{LEFT: ALMA band 6 image of V883 Ori, reproduced with permission from \citet{Cieza16} with a beam size of $29 \times38\,\mathrm{mas}$. RIGHT: Best model image from the GRAVITY data, as fitted with PMOIRED, computed $2.4\,\mathrm{\mu m}$. The flux values are arbitrary, as only relative fluxes between model components can be modelled. Note the scale in arcseconds on the left and milli-arcseconds on the right. The dashed white lines show the major-axis position angle (PA) of each model/image. The coloured markers are the centre of the GRAVITY image (RIGHT), showing the central position of each of the geometric model components.}
    \label{fig:GRAV_comp}
\end{figure*}

The final model image is shown in Figure\,\ref{fig:GRAV_comp} alongside a larger-scale image of the outer discs as seen with ALMA \citep{Cieza16}. The model used to describe the GRAVITY data also provides a good fit to the AMBER data; however, the parameters cannot be further constrained because the complex model is overfit by the poor-quality, scattered AMBER data.

V883\,Ori does exhibit closure phase signals up to $\sim 10^\circ$. We attempted various methods of modelling these, including the presence of a companion, in the form of an additional off-centre point source (see Section\,\ref{Companions}). However, the only model that could realistically describe the closure-phase signals indicates a very small offset in the disc position relative to the central star. Such a model is often invoked to describe asymmetries arising from the disc's projected inclination, in which the near side of an inclined disc is slightly shadowed by the flared outer disc, while the far side is not.

\begin{table}[]
    \centering
    \begin{tabular}{c c}
     \textbf{Parameter} & \textbf{Value} \\
     \hline
     \noalign{\smallskip}
     Background  & \\
     \hline
     \noalign{\smallskip}
     $f_0$ & $5.0$ \\
     \hline
     \noalign{\smallskip}
     Inner Gaussian  & \\
     \hline
     \noalign{\smallskip}
     $FWHM$ & $1.63\pm0.32\,\mathrm{mas}$ \\
     $INC$ & $43\pm17^\circ$ \\
     $PA$ & $109\pm32^\circ$ \\
     $f_A$ & $11.9\pm4.5$ \\
     $f_B$ & $16.0\pm1.2$ \\
     \hline
     \noalign{\smallskip}
     Outer Ring  & \\
     \hline
     \noalign{\smallskip}
     $R_C$ & $7.2\pm0.6\,\mathrm{mas}$ \\
     $R_{FWHM}$ & $3.4\pm0.4\,\mathrm{mas}$ \\
     $INC$ & $47\pm12^\circ$ \\
     $PA$ & $54\pm21^\circ$ \\
     $f_A$ & $3.3\pm1.2$ \\
     $f_B$ & $27.2\pm0.8$ \\
     \hline
    \end{tabular}
    \caption{Parameters of the best-fit parametric model for the GRAVITY data of V883\,Ori. The parameters $f_A$ and $f_B$ are constants in Equation\,\ref{eq:index} that model the spectral indices of the individual components.}
    \label{tab:V883_Grav_results}
\end{table}

 \section{Companion search} \label{Companions}

 Interferometric data are well-suited to detecting close companions within the interferometric field of view. For GRAVITY, the field of view is limited to the fibre size, around $60\,\mathrm{mas}$ on the UTs. We searched for such companions in our datasets. This modelling was done using \textit{PMOIRED} \citep{Merand22} and applied only to the GRAVITY data, which contain full closure-phase information at higher signal-to-noise ratios. Starting from the basic geometric models described in Section\,\ref{GeoMod}, \textit{PMOIRED} allows one to iterate an additional point source over a grid representing the field of view. For each iteration, we perform a fit and calculate the reduced chi-squared. This creates a chi-squared test and, later, a significance map; we describe this approach in detail in \citet{Gallenne15}. In addition, we inspect images from the GRAVITY acquisition camera, which provides an adaptive-optics-corrected H-band image with a $\sim2''$ field of view. 

 For both objects, we find no significant detection of a companion. We also find no object significant enough to be considered a candidate companion. 

 From the modelling, we can derive an upper limit on the contrast of any undetected companion for each object as a magnitude difference with the primary component within the $60\,\mathrm{mas}$ field of view. For V646\,Pup, the upper limit for an undetected companion is $\Delta \mathrm{mag} = 6.1$ in the K band, and for V883\,Ori, the limit is $\Delta \mathrm{mag} = 5.3$. Based on evolutionary tracks from \citep{Baraffe15} these magnitudes can be converted to upper mass limits for undetected companions. For V646\,Pup and V883\,Ori, these are $0.16\pm0.2\,\mathrm{M_\odot}$ and $0.5\pm0.3\,\mathrm{M_\odot}$ respectively.

\section{Discussion} \label{Discuss}

\subsection{V646 Pup}

V646\,Pup shows dramatic changes between the two epochs. In 2015, the inner disc is bright, contributing $\sim40\%$ of the total flux in the K band. But by 2024, the resolved disc has faded dramatically, contributing only $\sim7\%$ of the total flux. Throughout this change, the size of the disc has only changed marginally from a $FWHM$ of $6.12\pm0.49\,\mathrm{mas}$ to $5.61\pm0.82\,\mathrm{mas}$. The change in the star-to-disc flux ratio over this period indicates a dramatic fading of the system as a whole. To understand the system's evolution, we also analysed the light curves. 

WISE provides photometry covering the object throughout our observations, from 2014 to the present, with a cadence of $\sim6\,\mathrm{months}$. The light curves presented in Figure\,\ref{fig:Both_WISE} show that the brightness has been decreasing steadily since at least 2014. A long-term decrease in the brightness of V646\,Pup was also seen by \citet{Reipurth02,Siwak20}, who monitored the long-term visible brightness, noting a regular decrease of $0.018\,\mathrm{mag\,yr^{-1}}$ for at least 35 years. By comparing near-infrared 2MASS observations from 1999 and synthetic photometry adapted from \citet{Connelley18}, we can also estimate the fading rate across the NIR to be $0.039$, $0.046$ and $0.048\mathrm{mag\,yr^{-1}}$ in the J, H and K bands, respectively. The fading is strongest in the WISE light curves presented in this paper, of $0.055$ and $0.048\mathrm{mag\,yr^{-1}}$ at $3.3$ and $4.6\,\mathrm{\mu m}$, respectively. The greater fading at longer wavelengths strongly suggests the fading is related to changes in the disc. The available data clearly show that the accretion outburst of V646\,Pup is ending and the disc temperature is decreasing. The outburst has been going on since at least 1900 \citep{Reipurth02}, well over 100 years, during which time at least $1\times10^{-5}\,\mathrm{M_\odot}$ must have been accreted (assuming a constant accretion rate). Despite this fading, the SED (shown in Figure\,\ref{fig:AllSEDs}) maintains a strong excess across the visible and infrared, which suggests significant disc emission remains, in contrast to the geometric modelling. 

To reconcile this discrepancy, we propose that the outburst ends in an 'outside-in' fashion. During an outburst, the hot, viscously heated inner disc can extend from the stellar surface far through the disc; as the outburst slows and the inner disc is no longer replenished, this hot active region shrinks and is replaced by a cooler, passive disc. We propose that the outburst has not yet fully ended, but the hot active disc region is now very compact and below the resolution limit of our observations. As such, the active disc emission is now confused with the stellar point source in our interferometric models, while still providing the significant IR excess seen in the SED. In our two interferometric epochs, we change from modelling the hot active disc in 2015 to the cool passive disc in 2024. This is supported by the changing spectral slope derived in our modelling. In 2015, we find a steeper spectral slope ($f_B = -2.06$) than in 2024 ($f_B = -0.153$). A steep temperature gradient is normally associated with active heating mechanisms, such as viscous heating \citep{Pringle81}.

The K band sizes found in the 2015 and 2024 epochs are broadly consistent at $6.12\pm0.49\,\mathrm{mas}$ and $5.61\pm0.82\,\mathrm{mas}$, respectively. $6\,\mathrm{mas}$ corresponds to $6\,\mathrm{au}$ at a distance of $1040\,\mathrm{pc}$. Given the proposed changes in heating mechanisms, this is perhaps unexpected, as a cooler disc should appear larger. However, with the predicted presence in 2024 of an unresolved hot region close to the star, the contrast with the cooler, larger radii increases, giving the appearance of a smaller disc.

At both epochs, the best-fit model is face-on, with inclinations consistent with $0^\circ$, given the poorer AMBER data quality and low disc flux contribution in the GRAVITY epoch. Only model inclinations greater than $20^\circ$ provide a statistically significant increase in reduced chi-squared. ALMA observations by \citet{Kospal21} find a compact disc with a radius of just $24\pm3\,\mathrm{au}$ ($21\,\mathrm{mas}$) with an inclination being highly model dependent (e.g. a simple Gaussian fit finds $INC = 45\pm11^\circ$). However, the inclination appears inconsistent with our observations.

Two potential causes explain this discrepancy. Firstly, the beam of the ALMA observations ($0.1"$) was such that the disc was barely resolved and the beam could be partially contaminated by extended envelope emission. Alternatively, this could indicate the inner and outer discs are potentially misaligned, a phenomenon increasingly common in protoplanetary disc studies as the number of spatially resolved inner discs increases \citep{Benisty18,MuroArena20,Biddle25}. 

In \citet{Varga18} they employ a temperature gradient model to MIDI interferometric data in the mid-infrared (N band). They find an inner radius equal to the dust sublimation radius at $1.4\,\mathrm{au}$, a half-light radius of $23.4\,\mathrm{au}$, and a temperature exponent of $0.49$, consistent with other outbursting young stars \citep{Labdon21}. The MIDI data were taken in 2015, so they are roughly concurrent with the AMBER data used here; the pre-fading dataset shows a strong disc contribution to the visibilities, as expected.  

\subsection{V883 Ori}

V883\,Ori tells a more consistent story across the epochs of observation, with the 2009-12 AMBER results broadly consistent with those from the 2024 GRAVITY results. The spectrum of V883\ is dominated by strong disc emission, with very low stellar contribution in the K-band. Instead, we find evidence of a strong 'background' emission of completely resolved flux, a result of the deeply embedded nature of the object, with an $A_V = 20.8\,\mathrm{mag}$ as calculated by \citet{Carvalho25}.

Our modelling finds a two-component disc. A hot, compact inner disc modelled as a Gaussian with $FWHM = 1.63\pm0.32\,\mathrm{mas}\,(0.63\,\mathrm{au})$ and a slightly cooler outer disc modelled as a wide ring with central radius $R_C = 7.2\pm0.6\,\mathrm{mas}\,(2.79\,\mathrm{au})$ and a Gaussian radial profile of $R_{FWHM} = 3.4\pm0.4\,\mathrm{mas}\,(1.32\,\mathrm{au})$. This two-component model suggests two possible interpretations. Firstly, a simple temperature discontinuity, possibly caused by a transition in heating mechanisms from viscous to passive disc heating. The spectral slopes derived for each disc component indicate their physical temperatures, with the inner disc being hotter and the outer disc cooler. However, the inner disc also shows a steeper slope, often attributed to active heating mechanisms \citep{Pringle81}. Secondly, this could be interpreted as a physical gap in the disc, whose edges we lack the spatial resolution to fully resolve. Such a gap, if present, could indicate planet-formation processes in the inner disc, as is the favoured interpretation for the outer disc \citep{Cieza16}.

The orientations of the two disc components we model are inconsistent. The inner disc has an inclination of $43^\circ\pm17^\circ$ and position angle of $109^\circ\pm32^\circ$, while the outer ring has an inclination of $47^\circ\pm12^\circ$ and position angle $54^\circ\pm21^\circ$, although we note large uncertainties on these measurements. The primary origin of these uncertainties is the poor uv coverage of the GRAVITY observations; with only a single pointing, it is difficult to fully constrain the exact geometries of the individual components. Further observations are needed to probe any misalignment. The inclination of the inner component is consistent with that modelled by \citet{Carvalho25}, who found an inclination of $\sim38^\circ$ for their hot, compact inner disc. The inner rim of the \citet{Carvalho25} model is too small to be resolved in our observations, with a size of $0.065\,\mathrm{mas}$.

The orientations of our models are marginally consistent (within the large error bars of our measurements) with larger-scale observations; the ALMA study of \citet{Cieza16} found an inclination of $\sim38^\circ$ and a position angle of $\sim32^\circ$. Given the scale of the uncertainties in our modelling, it is not possible to determine if there is a misalignment between the inner and outer discs as has been seen in many protoplanetary systems \citep{Benisty18,MuroArena20,Biddle25}.

\subsection{Both discs in context}

The inner discs of FU Orionis objects exhibit a wide variety of morphologies. 

FU Ori itself has a very compact, hot inner disc that is well aligned with the outer disc \citep{Labdon21,Lykou22}. The compactness and temperature of FU Ori suggest that boundary-layer accretion and viscous heating are ongoing in the inner disc. A compact inner disc is also seen in V900\,Mon \citep{Lykou24}, and is expected from the first FUor theories \citep{Hartmann96}. Other interferometric FUor observations also suggest compact discs are the norm \citep{Millan-Gabet99,Eisner11}, while non-interferometric modelling of FUor-type discs show that compact discs are physically possible \citep{Carvalho25}. This is consistent with the view of V883 Ori presented in this paper, where the steep spectral slope suggests very high temperatures in the innermost regions, and the lack of a resolved inner rim to the dusty disc suggests a departure from standard magnetospheric accretion processes. V646\,Pup, on the other hand, is not compact, with an angular size of $\sim6\,\mathrm{mas}\,(6\,\mathrm{au})$ at 1040\,pc. This is more similar in size to discs observed in much more massive non-eruptive stars \citep{GRAVITY19,GRAVITY21}. 

Misalignments between the inner and outer discs are an increasingly common phenomenon as our observed sample increases \citep{Benisty18,MuroArena20,Ginski21,Biddle25}. Many different theories have been proposed as the cause of such misalignments, including infall events \citep{Ginski21}, disc tearing \citep{kraus20} or planets/companions on eccentric orbits \citep{Martin25}. We cannot comment on the cause of any potential misalignment between the inner and outer discs of V646 Pup, other than that we see no evidence of a companion within the interferometric or acquisition field of view.

We see no evidence of potential triggering mechanisms of the original FUor outbursts in our observations. The main mechanisms this work is sensitive to are close companions, of which we find no evidence. Several FUors are now known to be in binary systems (PR\,Ori \citep{Contreras26}, FU\,Ori \citep{Beck12}, and Z\,CMa \citep{Hinkley13}), but the separation of the companions is such that they are unlikely to trigger outbursts. Optical interferometry remains a powerful tool for tracing accretion outbursts, but observations will be required both before the outburst and during its onset.

Our results show that, in the case of V646 Pup, the inner discs of FUors can be highly dynamic, with changes in disc temperature and structure in just a few years. Previously, FUor discs had only been shown to evolve slowly during their protracted fading period.\citet{Bourdarot23} showed that FU\,Ori was slowly decreasing in size as it faded using almost 20 years of interferometric observations. Only recently have we seen how dynamic the inner discs of some FUors can be. Work by Daza, D. et al. (in prep.) on V960\,Mon reveal a changing shape and dissipating inner disc during the decade-long outburst which began in 2015.

The extreme changes in disc environment on short timescales must have dramatic effects on planet formation processes. FUor outbursts pump a huge amount of heat into the inner disc, dramatically affecting disc chemistry \citep{Zwicky24} and disc structure. It is not yet known how FUor outbursts affect planet formation efficiency in the terrestrial planet-forming region probed with optical interferometry. 

\section{Conclusions} \label{Conclusion}

\begin{itemize}
    \item We resolve the inner discs of two FUor objects at two different epochs. In the case of V646 Pup, we find that between 2015 and 2024 the inner disc has faded dramatically as the hot active inner disc decreased in size, leaving only a colder passive disc. This is supported by the WISE light curves and SpeX/SPHEREx spectroscopy, suggesting that V646\,Pup may have 'switched off'. 
    
    \item We find some evidence that the inner disc of V646\,Pup is misaligned with outer disc observations; however, the uncertainties do not allow for a robust conclusion. Meanwhile, V883\,Ori is consistent with outer disc ALMA observations within the error bars of the geometric modelling.

    \item We find that the size and flux of the inner disc of V883\,Ori have remained consistent within the uncertainties across the almost 10-year baseline of our observations. This is consistent with the long-term disc brightness stability seen in the object's photometric trends. 

    \item There is evidence for either a gap or a temperature discontinuity within the inner disc of V883\,Ori at approximately $\sim0.63\,\mathrm{au}$. We find no evidence of a gap-carving companion. This may correspond to the boundary between an actively heated inner disc and a passively heated disc.

    \item We rule out the presence of a companion within the interferometric field of view of V646\,Pup and V883\,Ori and provide upper limits of $0.16$ and $0.5\,\mathrm{M_\odot}$ for undetected companions. We also find no evidence of companions within the acquisition field of view of $\sim 2''$.

\end{itemize}

\begin{acknowledgements}
    Based on observations made with ESO Telescopes at the La Silla Paranal Observatory under programme IDs 384.D-0482(B), 084.C-0848(A), 086.C-0684(B), 088.C-0868(A), 094.C-0476(C), 110.242N.001, 113.26BL.002.
    This research has made use of the VizieR catalogue access tool, CDS, Strasbourg, France. The original description of the VizieR service was published in \cite{Vizier}. 
    This work was also supported by the NKFIH NKKP grant ADVANCED 149943, which has been implemented with the support provided by the Ministry of Culture and Innovation of Hungary from the National Research, Development and Innovation Fund, financed under the NKKP ADVANCED funding scheme.
    FCSM received financial support from the European Research Council (ERC) under the European Union’s Horizon 2020 research and innovation programme (ERC Starting Grant "Chemtrip", grant agreement No 949278).
\end{acknowledgements}

\bibliographystyle{aa}
\bibliography{REF}

\appendix

\section{Photometric sources} \label{sec:AppPhot}

\begin{table}[]
    \caption{\label{table:PhotV646} Photometry sources for V646 Pup as shown in Figure\,\ref{fig:AllSEDs}.}
    \centering
    \begin{tabular}{c c c c } 
        \hline
        \noalign{\smallskip}
        Wavelength [$\mathrm{\mu m}]$ & Flux [Jy] & Epoch &Vizier Catalogue  \\ [0.5ex]
        & & & Reference \\
        \hline
        \noalign{\smallskip}
        0.35 &  0.00177 & 2020 & I/360/syntphot \\
        0.48 &  0.0155 & 2020 & I/360/syntphot \\
        0.50 &  0.0217 & 2018 & I/345/gaia2 \\
        0.62 &  0.0419 & 2018 & I/345/gaia2 \\
        0.65 &  0.0483 & 2020 & I/360/syntphot \\
        0.77 &  0.0742 & 2018 & I/345/gaia2 \\
        1.3 &   0.331 & 2003 & II/246/out \\
        1.6 &   0.474 & 2003 & II/246/out \\
        2.2 &   0.464 & 2003 & II/246/out \\
        3.3 &   0.287 & 2010 & II/311/wise \\
        4.6 &   0.296 & 2010 & II/311/wise \\
        8.6 &   0.505 & 2015 & II/338/catalog \\
        11.6 &  0.448 & 2010 & II/311/wise \\
        18.4 &  0.943 & 2015 & II/338/catalog \\
        22.1 &  1.14 & 2010 & II/311/wise \\
        70.0 & 1.024 & 2011 & VIII/106/hppsc070 \\
        100.0 & 0.831 & 2011 & VIII/106/hppsc100 \\
        160.0 & 0.840 & 2011 & VIII/106/hppsc160 \\
        \hline
    \end{tabular}
    \end{table}

\begin{table}[]
    \caption{\label{table:PhotV883} Photometry sources for V883 Ori as shown in Figure\,\ref{fig:AllSEDs}.}
    \centering
    \begin{tabular}{c c c c} 
        \hline
        \noalign{\smallskip}
        Wavelength [$\mathrm{\mu m}]$ & Flux [Jy] & Epoch & Vizier Catalogue  \\ [0.5ex]
        & & & Reference \\
        \hline
        \noalign{\smallskip}
        0.48 &   3.11e-07 & 2020 & I/360/syntphot  \\
        0.62 &   8.74e-05 & 2018 & I/345/gaia2  \\
        0.77 &   0.00117 & 2018 & I/345/gaia2 \\
        1.3 &    0.32 & 2003  &  II/246/out \\
        1.6 &    2.05 & 2003  &  II/246/out \\
        2.2 &    5.67 & 2003  &  II/246/out \\
        3.4 &    10.5 & 2010   &  II/311/wise \\
        4.6 &    25.6 & 2010  &  II/311/wise \\
        11.6 &   41.8 & 2010  &  II/311/wise \\
        22.1 &   82.5 & 2010  &  II/311/wise \\
        70.0 & 132.7 & 2011 & VIII/106/hppsc070 \\
        100.0 & 112.5 & 2011 & VIII/106/hppsc100 \\
        160.0 & 75.8 & 2011 & VIII/106/hppsc160 \\
        447.0 &  9.04 & 2000  &  J/ApJS/175/277/maps \\
        855.0 &  1.25 & 2000  &  J/ApJS/175/277/maps \\
        1118.6 & 1.04 &  2006 &  J/ApJS/208/14/bgpsv2 \\
        \hline
    \end{tabular}
    \end{table}

\section{Corner plots for visibility fits} \label{AppA}

    \begin{figure}[]
        \centering
        \includegraphics[scale=0.4]{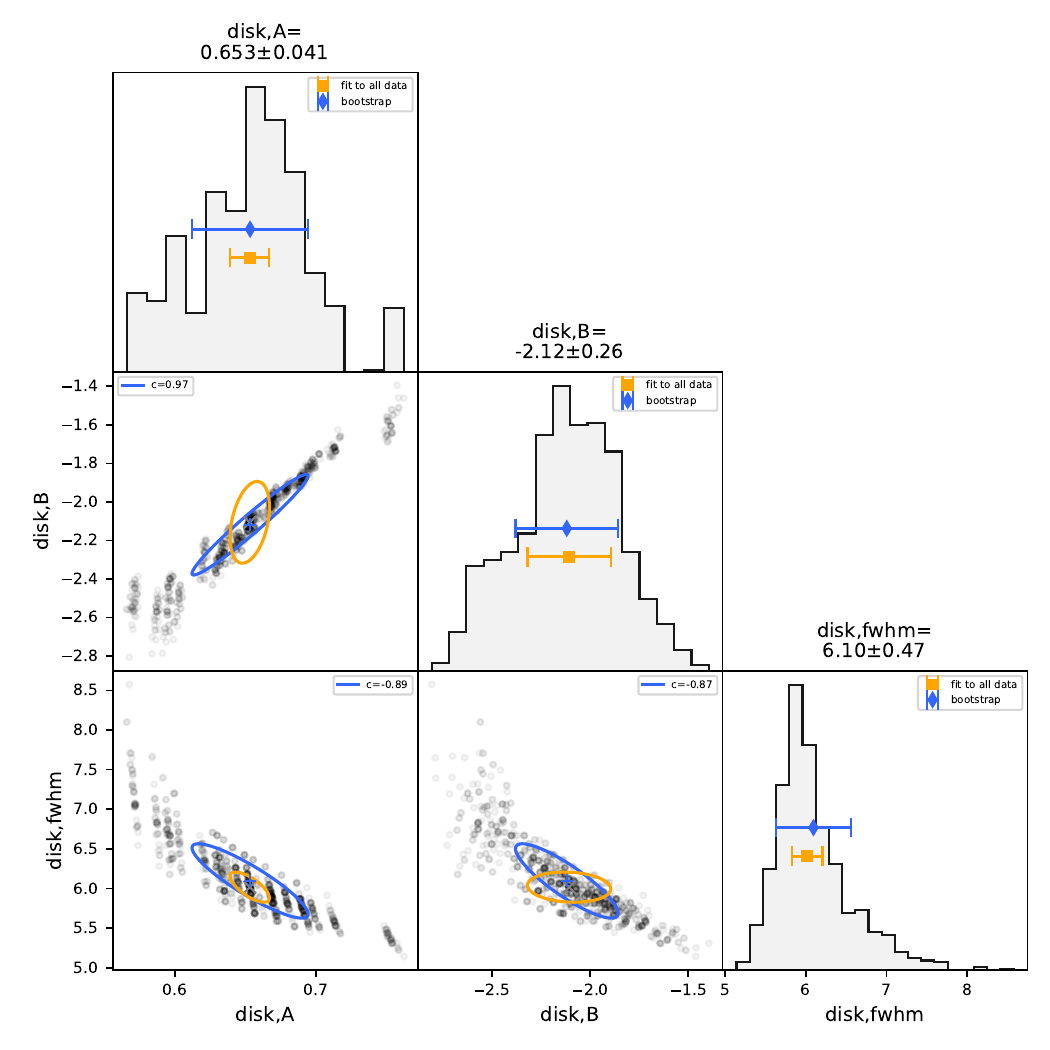}
        \caption{Corner plots the geometric model fit to the AMBER data of V646 Ori. The results of 1000 bootstrapped fits without Baysian posteriors in order to demonstrate the stability of fitting process and accurately estimate errors on fitted parameters. The orange contours show the results of a single fit, while the blue contours show those from the bootstrapped fits. The inclination is consistent with $0^\circ$.}
        \label{fig:V646AMBERCorner}
    \end{figure}
    
 \begin{figure}[]
        \centering
        \includegraphics[scale=0.4]{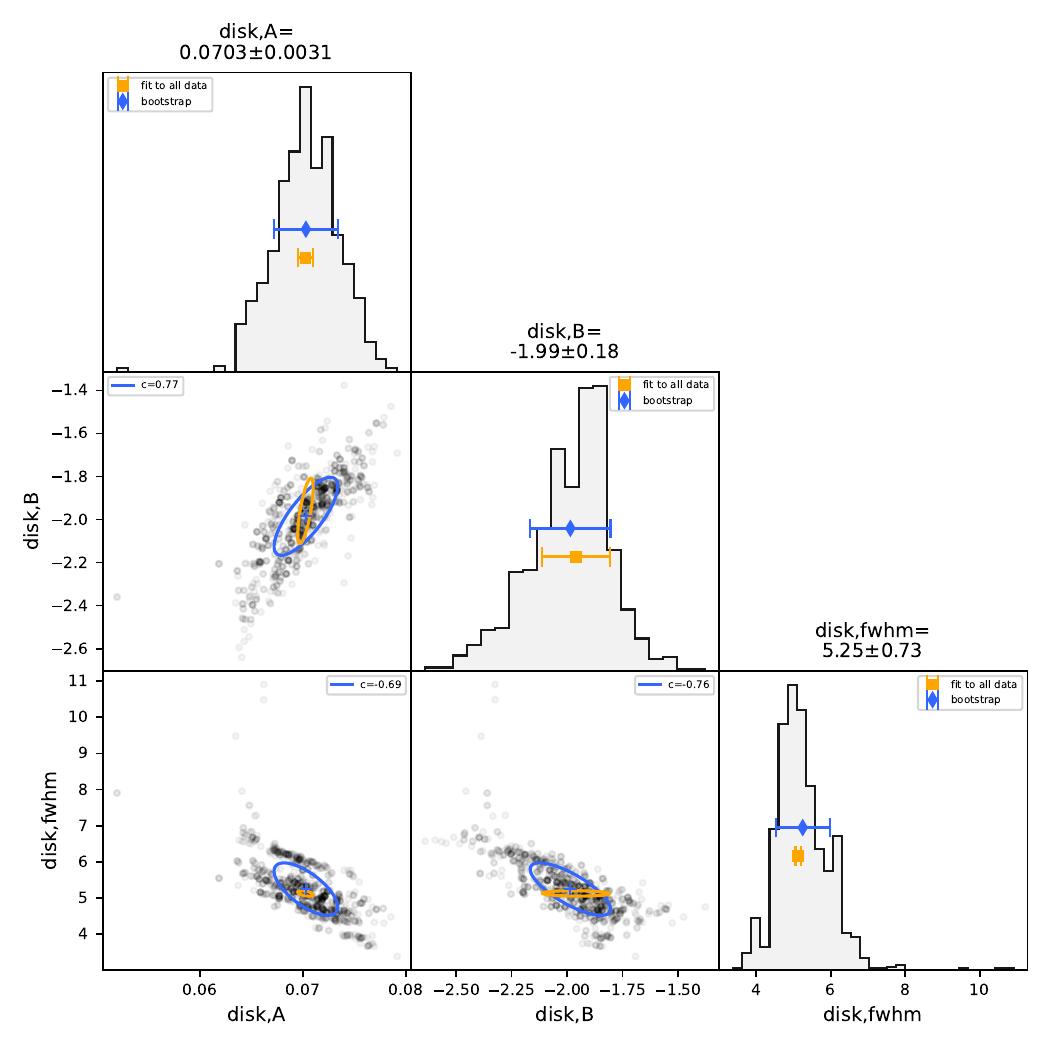}
        \caption{Same as Figure \ref{fig:V646AMBERCorner} but for the GRAVITY data. The inclination is consistent with $0^\circ$.}
        \label{fig:V646GRAVITYCorner}
    \end{figure}

 \begin{figure*}[]
 \sidecaption
        \centering
        \includegraphics[width=12cm]{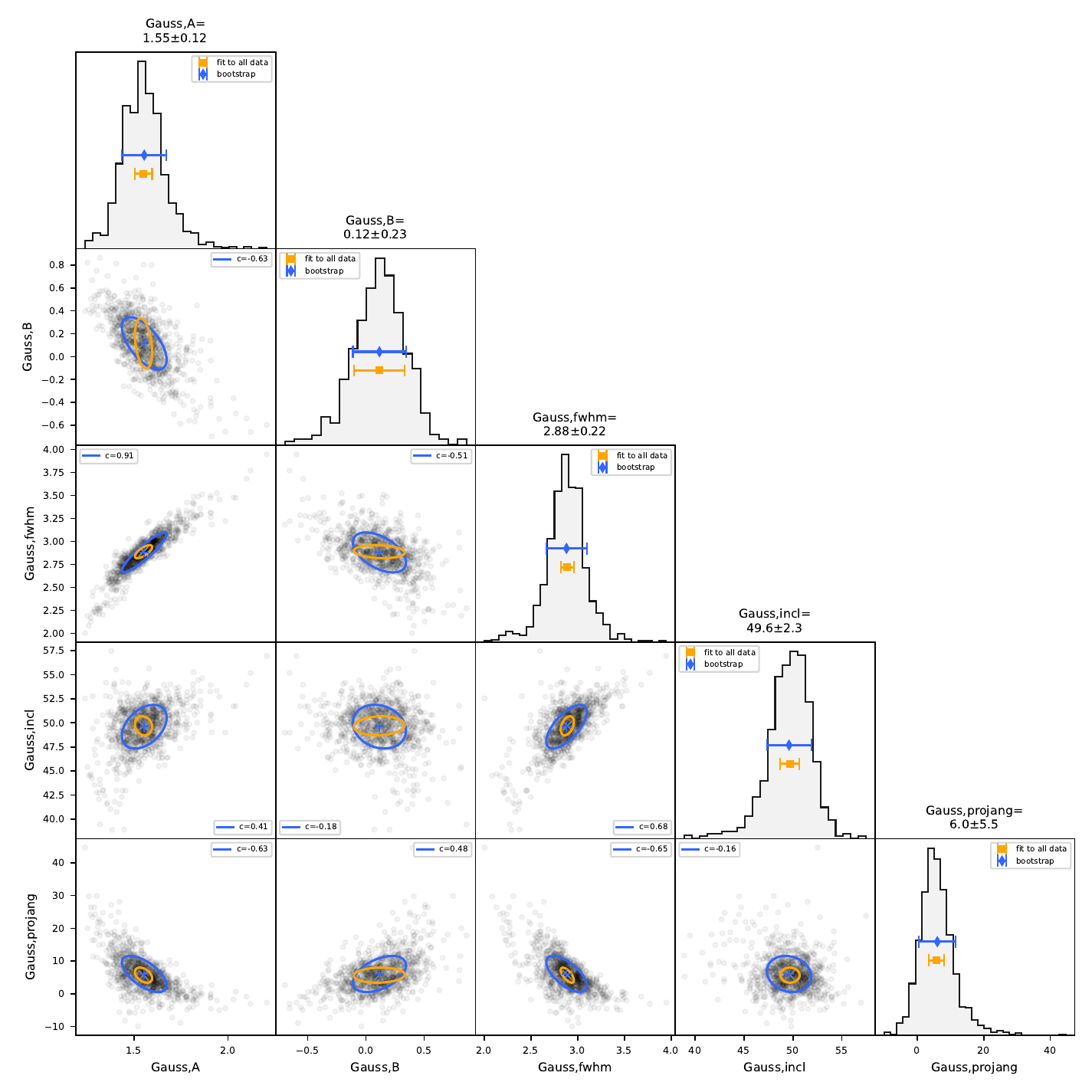}
        \caption{Corner plots the geometric model fit to the AMBER data of V883 Ori, the result of 1000 bootstrapped fits. The orange contours show the results of a single fit, while the blue contours show those from the bootstrapped fits.}
        \label{fig:V883AMBERCorner}
    \end{figure*}

 \begin{figure*}[]
        \centering
        \includegraphics[scale=0.7]{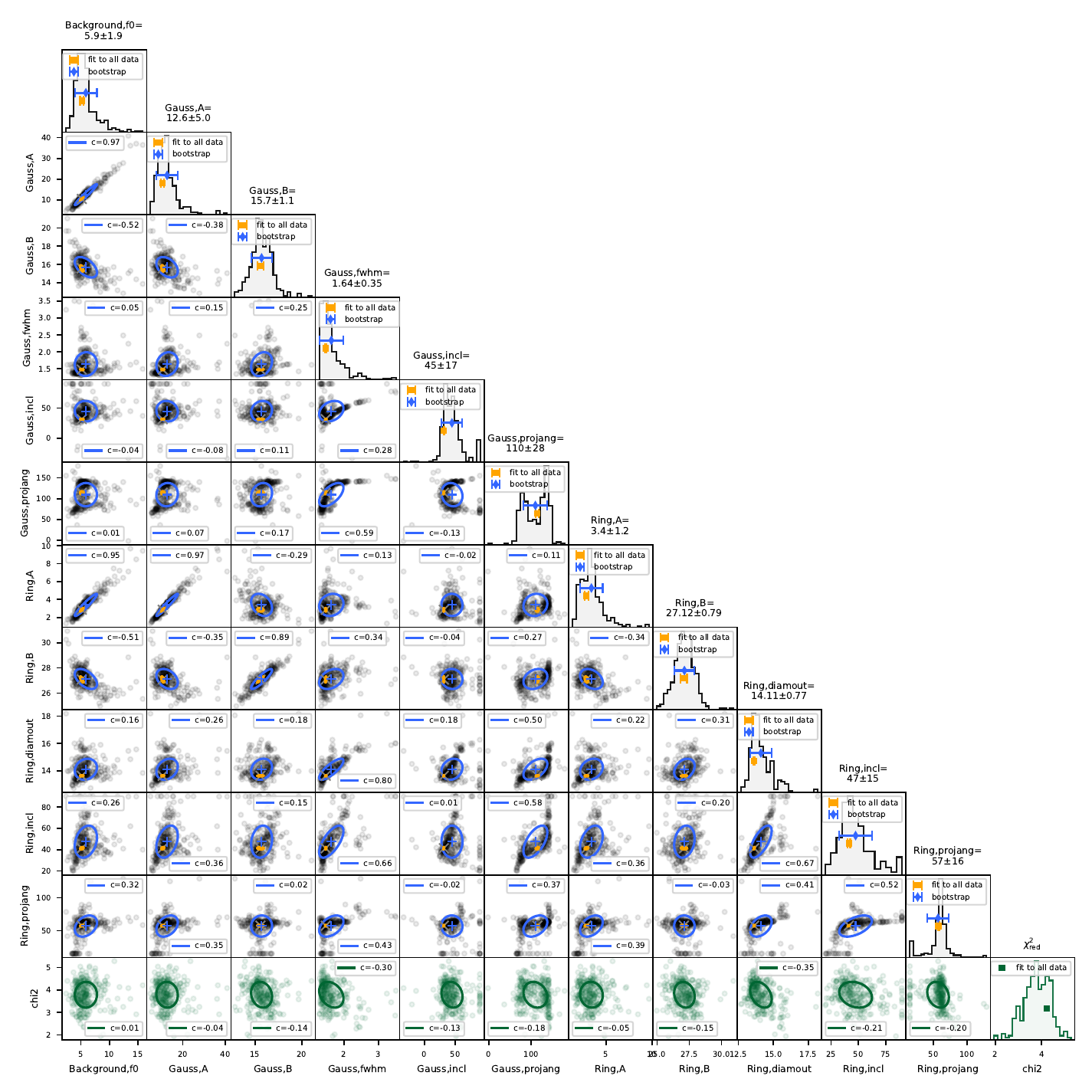}
        \caption{Corner plots the geometric model fit to the GRAVITY data of V883 Ori, the result of 1000 bootstrapped fits. The orange contours show the results of a single fit, while the blue contours show those from the bootstrapped results.}
        \label{fig:V883GRAVITYCorner}
    \end{figure*}

\section{uv coverage} \label{AppUV}

 \begin{figure}[]
        \centering
        \includegraphics[scale=0.5]{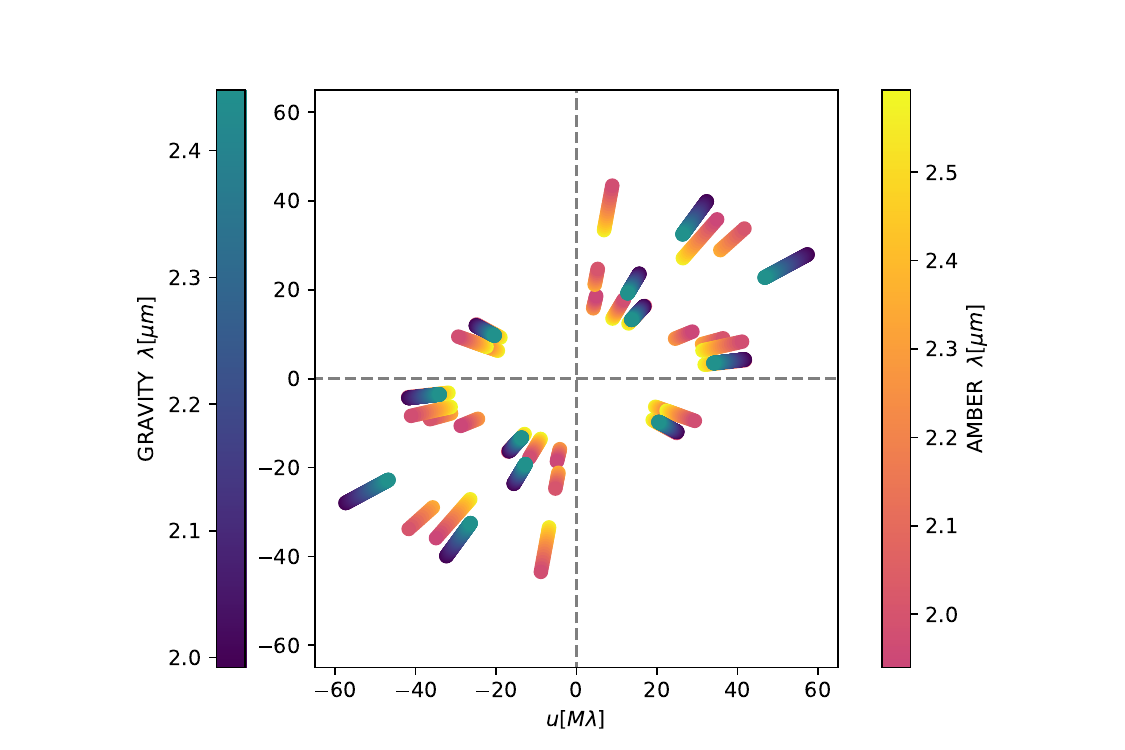}
        \caption{uv coverage for the GRAVITY and AMBER observations of V883 Ori. The Blue/Green data points represent the GRAVITY data, while the pink/orange data points represent the AMBER data. All epochs of observation are show in the same plot.}
        \label{fig:V883_UV}
    \end{figure}

 \begin{figure}[]
        \centering
        \includegraphics[scale=0.5]{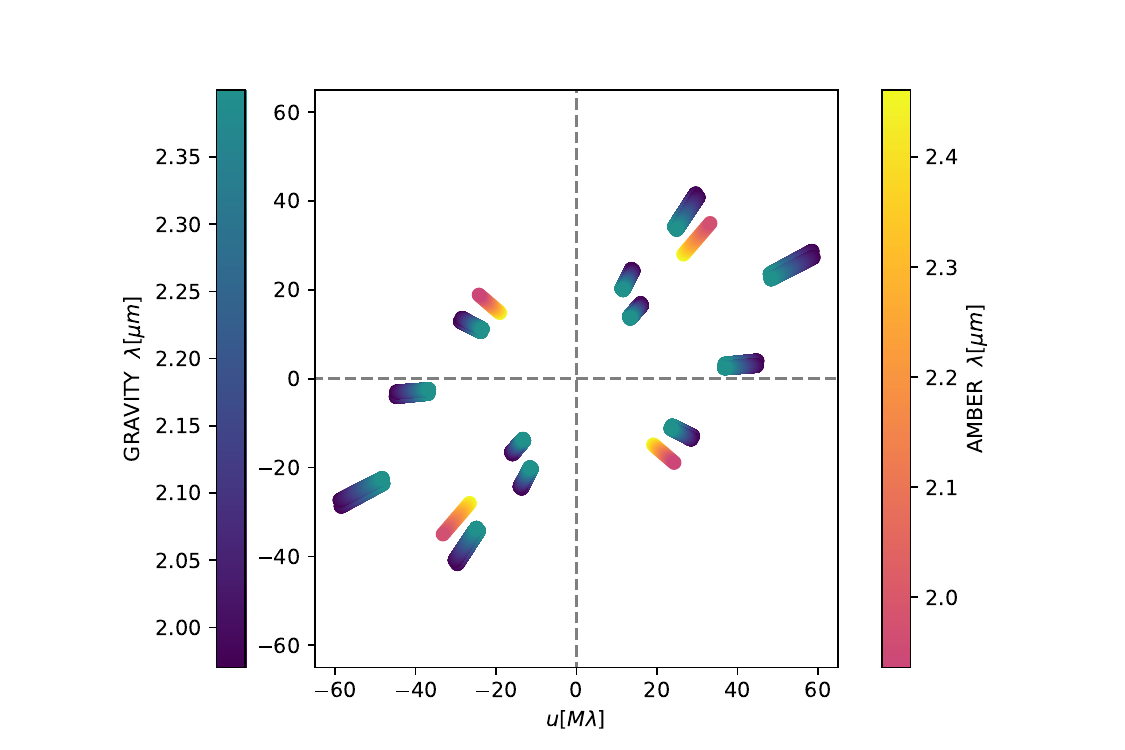}
        \caption{uv coverage for the GRAVITY and AMBER observations of V646 Pup. The Blue/Green data points represent the GRAVITY data, while the pink/orange data points represent the AMBER data. All epochs of observation are show in the same plot.}
        \label{fig:V883_UV}
    \end{figure}

\end{document}